\documentclass[conference,compsoc]{IEEEtran}
\usepackage{amsmath,amssymb,booktabs,graphicx,xcolor,url,array}
\usepackage{newtxtext,newtxmath}
\usepackage{cite}
\usepackage{balance}
\usepackage{tikz}
\usepackage{listings}
\usetikzlibrary{positioning,arrows.meta,calc,fit}
\usepackage[hidelinks]{hyperref}
\makeatletter\g@addto@macro\UrlBreaks{\do\-}\makeatother
\newcommand{\code}[1]{\texttt{\small #1}}

\newcommand{\tablesmall}{\footnotesize\setlength{\tabcolsep}{3pt}}
\newcommand{\pp}[1]{\textit{#1}}
\begin{document}
\title{Silent Information Loss in Cyber Threat Intelligence Exchange for Generative-AI Cybercrime}
\author{
\IEEEauthorblockN{Theodoros Nestoridis\IEEEauthorrefmark{1},
Nikolaos Kekatos\IEEEauthorrefmark{1},
Georgios Koutidis\IEEEauthorrefmark{1},
Mihaela Curca\IEEEauthorrefmark{2},
Alexios Lekidis\IEEEauthorrefmark{3} and
Tom Nianios\IEEEauthorrefmark{1}}
\IEEEauthorblockA{\IEEEauthorrefmark{1}Clone Systems, Larnaca, Cyprus\\ $\{$tnestoridis, nkekatos, gkoutidis, tnianios$\}$@clone-systems.com}
\IEEEauthorblockA{\IEEEauthorrefmark{2}Romanian National Cyber Security Directorate (DNSC), Bucharest, Romania, mihaela.curca@dnsc.ro}
\IEEEauthorblockA{\IEEEauthorrefmark{3}University of Thessaly, Larissa, Greece, alekidis@uth.gr}
}

\maketitle
{\renewcommand{\thefootnote}{}\footnotetext{\copyright~2026 IEEE. Personal use of this material is permitted. Permission from IEEE must be obtained for all other uses, in any current or future media, including reprinting/republishing this material for advertising or promotional purposes, creating new collective works, for resale or redistribution to servers or lists, or reuse of any copyrighted component of this work in other works. This work has been accepted for publication in the workshop proceedings of the 2026 IEEE International Conference on Big Data (BigData 2026), 9th Annual Workshop on Cyber Threat Intelligence and Hunting (CyberHunt 2026).}}
\begin{abstract}
Threat-intelligence platforms exchange records in the STIX format, and a record can carry extension fields that the format itself does not define. Investigators who share cases of offenders using generative AI need such fields to record which model was used, how it was accessed, for what purpose, and which files it produced. In this paper, we test whether these facts can still be found after the records are imported into, or exchanged between, two open-source platforms, MISP and OpenCTI. We define typed extensions for these facts, load incident records built from public reports, and count a fact as kept only if the platform's own search finds it again. The ordinary import kept none of the provider, access and purpose facts on either platform, and an unrelated control extension was lost in the same way. An export from MISP into OpenCTI delivered none of the facts, and neither platform reported an error. The loss is silent and concerns extension handling in general. Each platform's own route for custom data kept most facts, but these routes do not carry facts between platforms. We recommend that importers report the extension properties they drop and that sharing communities test exchange routes by what the receiver can retrieve.
\end{abstract}


\section{Introduction}\label{sec:intro}
Cyber threat intelligence (CTI) is shared so that the facts one organisation records can be used by others~\cite{stix21}. Sharing platforms such as MISP and OpenCTI exchange these facts in standard formats~\cite{mispstix,opencti}, and the formats are extended through extension definitions~\cite{stix21,stixedp}. Pipelines that grade threat intelligence by confidence before enforcement~\cite{kekatos2026cti} and platforms for cross-border cybersecurity, compliance and forensics~\cite{kekatos2026cyberbridge,kekatos2026cyberfort} rely on this exchange to reach other organisations. Offenders now use generative AI to write lures, forge documents and produce deepfakes, and providers and investigators report such cases~\cite{openai,anthropic25,gtig25}. Investigators who share these cases need to record which generative model an offender used, how it was accessed, for what purpose and which files it produced~\cite{openai,marchal}. These facts are new to CTI, and whether they survive the platforms through which intelligence is shared has not been measured~\cite{sokcti}.

\begin{figure}[!t]
\centering
\input{figs/figstyle}
\def\aixcw{9.6}   %
\def\aixch{6.6}   %
\begin{tikzpicture}[fig]
\def\xa{25.5}\def\xb{57.1}   %
\node[font=\figtag,anchor=south] at (\xa+1.5*\aixcw,7.6) {MISP};
\node[font=\figtag,anchor=south] at (\xb+1.5*\aixcw,7.6) {OpenCTI};
\draw[line width=0.5pt] (\xa,7.4)--(\xa+3*\aixcw-0.6,7.4);
\draw[line width=0.5pt] (\xb,7.4)--(\xb+3*\aixcw-0.6,7.4);
\foreach \x in {\xa,\xb}{
  \node[font=\rmfamily\fontsize{6.5}{7}\selectfont,anchor=south,align=center] at (\x+0.5*\aixcw,0.6) {\textbf{Typed}\\[-1pt]{\figsmall\color{muted}import}};
  \node[font=\rmfamily\fontsize{6.5}{7}\selectfont,anchor=south,align=center] at (\x+1.5*\aixcw,0.6) {Labels\\[-1pt]{\figsmall\color{muted}import}};
  \node[font=\rmfamily\fontsize{6.5}{7}\selectfont,anchor=south,align=center] at (\x+2.5*\aixcw,0.6) {Own\\[-1pt]{\figsmall\color{muted}route}};
}
\foreach \lab/\tot/\va/\vb/\vc/\vd/\ve/\vf [count=\i from 0] in {
  {Object names}/66/44/65/66/0/8/66,
  {Provider, access,\\purpose}/63/0/0/63/0/28/63,
  {File flag, kind}/38/0/0/38/0/0/0,
  {Derivation,\\action links}/51/0/5/51/9/26/51}{
  \pgfmathsetmacro{\y}{-\i*(\aixch+1.0)}
  \node[anchor=east,inner sep=0,align=right] at (\xa-1.0,\y-0.5*\aixch) {\lab\\[-1.5pt]{\figsmall\color{muted}\tot\ facts}};
  \foreach \v [count=\j from 0] in {\va,\vb,\vc,\vd,\ve,\vf}{
    \pgfmathtruncatemacro{\vv}{\v}
    \pgfmathtruncatemacro{\tt}{\tot}
    \pgfmathtruncatemacro{\pct}{round(70*\vv/\tt)}
    \pgfmathsetmacro{\x}{ifthenelse(\j<3,\xa,\xb) + mod(\j,3)*\aixcw}
    \ifnum\vv=0
      \draw[gridg,line width=0.4pt] (\x+0.3,\y-\aixch) rectangle (\x+\aixcw-0.3,\y);
      \node[text=muted,font=\figsmall] at (\x+0.5*\aixcw,\y-0.5*\aixch) {0};
    \else
      \fill[black!\pct!white] (\x+0.3,\y-\aixch) rectangle (\x+\aixcw-0.3,\y);
      \ifnum\pct>45
        \ifnum\vv=\tt
          \node[text=white,font=\figtext\bfseries] at (\x+0.5*\aixcw,\y-0.5*\aixch) {\vv};
        \else
          \node[text=white,font=\figtext] at (\x+0.5*\aixcw,\y-0.5*\aixch) {\vv};
        \fi
      \else
        \node[text=ink,font=\figtext] at (\x+0.5*\aixcw,\y-0.5*\aixch) {\vv};
      \fi
    \fi
  }
}
\pgfmathsetmacro{\yf}{-2*(\aixch+1.0)}
\fill[white] (\xb+2*\aixcw+0.3,\yf-\aixch) rectangle (\xb+3*\aixcw-0.3,\yf);
\draw[gridg,line width=0.4pt] (\xb+2*\aixcw+0.3,\yf-\aixch) rectangle (\xb+3*\aixcw-0.3,\yf);
\node[text=muted,font=\figsmall\itshape] at (\xb+2.5*\aixcw,\yf-0.5*\aixch) {n/a};

\end{tikzpicture}
\caption{Facts of the 12 Original-set records found again after loading, by route (218 facts; the second row includes automation levels). Darker means a larger share, bold means all, n/a means no slot. In OpenCTI, 25 of the 51 label links were not measured (Section~\ref{sec:import}).}\label{fig:takehome}
\end{figure}

Consider an investigator reading a public report about ProKYC~\cite{atlas}, a tool that makes a forged identity document and a deepfake selfie video with the same face~\cite{cointel}. The investigator wants to record the tool, the two files, that the tool generated the video, and that the video was made to match the document~\cite{cointel}. The Structured Threat Information Expression (STIX)~2.1~\cite{stix21} and a related ontology for digital evidence~\cite{case17,caseorg} can say that a tool and two files exist, but neither provides a standard typed construct that records which generative model produced an artifact, for what purpose, and from which source artifact. That detail ends up in free text, which a machine cannot readily search~\cite{sokcti}. In the public releases of MITRE's ATLAS and ATT\&CK knowledge bases, the items that describe offender use of generative AI mention the model only in free text, and none links an action to a model or a file to its source~\cite{atlas}.

Representing these facts in a valid typed form is not the same as sharing them. The STIX specification permits consumers to ignore unsupported extensions~\cite{stix21,stixedp}. Dropping them is therefore allowed, but the import result does not say which facts were dropped, so the loss is silent. MISP and OpenCTI each convert STIX into their own internal model on import~\cite{mispstix,opencti}. Information can therefore be lost at three stages, since a fact may not be stored, may be stored but not be queryable, or may not be delivered through an exchange route~\cite{mispissue}. Each lost fact type removes a search or filter that an investigator would otherwise run. Without the model identity, incidents cannot be correlated by the model they used, and without the access mode they cannot be filtered by whether a hosted service or a locally run model was involved~\cite{openai,marchal}. Without the purpose, a search for impersonation or content drafting does not find the incident, and without the AI-generated marker and the derivation, a forged document cannot be traced to the deepfake made to match it~\cite{marchal,cointel}.

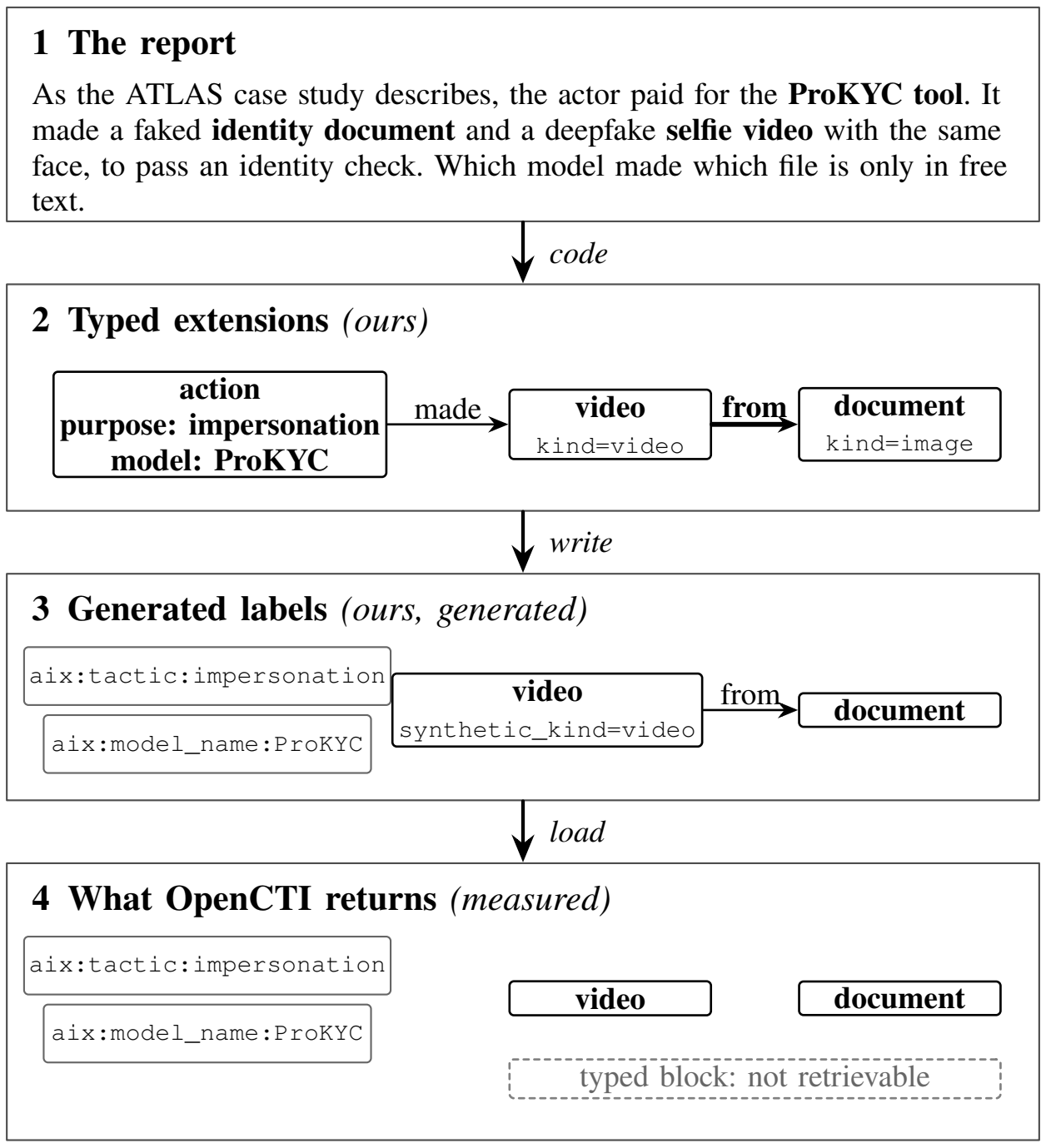
\begin{figure}[t]
\centering
\begin{tikzpicture}[x=1mm,y=1mm,font=\footnotesize,line cap=round,line join=round,
  pane/.style={draw=black!70,line width=0.4pt,minimum width=82mm,anchor=north west},
  ttl/.style={font=\footnotesize\bfseries,anchor=north west,inner sep=0},
  tagb/.style={font=\scriptsize\scshape,draw=black,line width=0.4pt,fill=white,inner sep=1.2pt,anchor=south east},
  ob/.style={draw=black,line width=0.5pt,rounded corners=1pt,fill=white,align=center,inner sep=1.4pt,minimum width=16mm,font=\scriptsize},
  lb/.style={draw=black!60,line width=0.4pt,rounded corners=1pt,fill=white,inner sep=1.1pt,minimum width=26mm,minimum height=4.6mm,align=center,font=\ttfamily\fontsize{5.6}{6.6}\selectfont},
  gh/.style={draw=black!50,dash pattern=on 1.2pt off 1.2pt,line width=0.5pt,rounded corners=1pt,inner sep=1.2pt,font=\scriptsize,text=black!60},
  nt/.style={font=\scriptsize\itshape,text=black!70,inner sep=0},
  lk/.style={-{Stealth[length=1.6mm,width=1.3mm]},line width=0.5pt},
  fl/.style={-{Stealth[length=2.2mm,width=1.8mm]},line width=0.8pt}]
\def\ca{17}\def\cb{48}\def\cc{71}\def\cl{16}
\node[pane,minimum height=17mm] (p1) at (0,0) {};
\node[ttl] at (2,-1.8) {1\enspace The report};
\node[anchor=north west,text width=78mm,inner sep=0,font=\scriptsize] at (2,-6) {As the ATLAS case study describes, the actor paid for the \textbf{ProKYC tool}. It made a faked \textbf{identity document} and a deepfake \textbf{selfie video} with the same face, to pass an identity check. Which model made which file is only in free text.};
\node[pane,minimum height=18mm] (p2) at (0,-22) {};
\node[ttl] at (2,-23.8) {2\enspace Typed extensions \textmd{\itshape(ours)}};
\node[ob] (a2) at (\ca,-33.2) {\textbf{action}\\{\scriptsize\bfseries purpose: impersonation}\\{\scriptsize\bfseries model: ProKYC}};
\node[ob] (v2) at (\cb,-33.2) {\textbf{video}\\{\ttfamily\fontsize{5.6}{6.6}\selectfont kind=video}};
\node[ob] (d2) at (\cc,-33.2) {\textbf{document}\\{\ttfamily\fontsize{5.6}{6.6}\selectfont kind=image}};
\draw[lk] (a2) -- node[above,font=\scriptsize,inner sep=1pt] {made} (v2);
\draw[lk,line width=1.1pt] (v2) -- node[above,font=\scriptsize\bfseries,inner sep=1pt] {from} (d2);
\node[pane,minimum height=18mm] (p3) at (0,-45) {};
\node[ttl] at (2,-46.8) {3\enspace Generated labels \textmd{\itshape(ours, generated)}};
\node[lb] (l3a) at (\cl,-53.2) {aix:tactic:impersonation};
\node[lb] (l3b) at (\cl,-58.6) {aix:model\_name:ProKYC};
\node[ob] (v3) at (43,-55.9) {\textbf{video}\\{\ttfamily\fontsize{5.6}{6.6}\selectfont synthetic\_kind=video}};
\node[ob] (d3) at (\cc,-55.9) {\textbf{document}};
\draw[lk] (v3) -- node[above,font=\scriptsize,inner sep=1pt] {from} (d3);
\node[pane,minimum height=22mm] (p4) at (0,-68) {};
\node[ttl] at (2,-69.8) {4\enspace What OpenCTI returns \textmd{\itshape(measured)}};
\node[lb] (l4a) at (\cl,-76.2) {aix:tactic:impersonation};
\node[lb] (l4b) at (\cl,-81.6) {aix:model\_name:ProKYC};
\node[ob] (v4) at (\cb,-78.8) {\textbf{video}};
\node[ob] (d4) at (\cc,-78.8) {\textbf{document}};
\node[gh,minimum width=39mm] at ($(v4)!0.5!(d4)+(0,-6.4)$) {typed block: not retrievable};
\foreach \a/\b/\v in {p1/p2/code,p2/p3/write,p3/p4/load}
  \draw[fl] (\a.south) -- node[right=0.8mm,font=\scriptsize\itshape] {\v} (\b.north);
\end{tikzpicture}
\caption{One incident (ProKYC) from the report to what OpenCTI shows. The facts are coded as typed extensions (2) and also written as plain labels (3). After import, OpenCTI keeps the object names and the labels but not the typed block (4).}\label{fig:idea}
\end{figure}

In this paper, we test whether facts about offenders' use of generative AI can still be found after import into, and exchange between, two open-source threat-intelligence platforms, MISP and OpenCTI~\cite{mispstix,opencti}. We first define three typed extensions for STIX~2.1 and for the Unified Cyber Ontology with its Cyber-investigation Analysis Standard Expression (UCO/CASE) (Fig.~\ref{fig:idea}, stage~2). They record the model behind an action, how it was accessed, the purpose of the action, and the files it produced with what each derives from (Section~\ref{sec:design}). A generator writes the STIX, UCO/CASE, MISP and OpenCTI files and a set of semantic checks from one definition~\cite{shacl,prov}. We then build incident records from public reports, with AI agents doing the screening and annotation~\cite{atlas,aiid} (Section~\ref{sec:eval}). Finally, we load 48 records into both platforms and count, fact by fact, what the platform's own search finds after the ordinary import, after an exchange between the platforms, through each platform's own route for custom data, and through plain labels (Section~\ref{sec:res}).

The main finding is that the ordinary STIX import did not keep our typed fields in the tested routes. Of 63 provider, access-mode and purpose facts, a search through either platform's interface found none, whereas each platform's own custom-data route kept all 63 (Fig.~\ref{fig:takehome}; 12 records). The same pattern held on all 48 loaded records and for a control extension unrelated to AI, so the loss concerns extension handling in general, not AI facts as such~\cite{stixedp}. Exported from MISP into OpenCTI, none of 218 facts arrived, and no error was raised. The own routes are consumer-specific stores and do not serve as exchange formats, and labels keep only part of the facts~\cite{mispstix}.

A typed field has a declared data type and allowed values, checked by a schema or by shape constraints in the Shapes Constraint Language (SHACL)~\cite{shacl}. A label is the same fact as plain text in a standard field. A flat encoding stores facts as custom properties without a schema. The ordinary import is a platform's default loading of STIX files, and a platform's own route is its own way of storing custom data (object templates in MISP, custom fields in OpenCTI)~\cite{mispstix,opencti}. The Original set holds 12 records (218 case-model facts), the Loaded set 48 (the 12 plus 36 further records) and the Annotated set 44 (Table~\ref{tab:sets}).

\section{Representing Generative-AI Use in CTI}\label{sec:design}
We first define the facts that an investigator needs to record and then the three extensions and the generator that encode them. These extensions are the reference representation for the measurements in Section~\ref{sec:res}.

\subsection{Facts and Extensions}\label{sec:req}
Eight competency questions were frozen before any case was modelled, each with a third-party source. They ask which model was used and for what, which files are AI-generated and what each derives from, which action made a file, which files share a model, how the model was accessed, and how certain the origin is. Five design principles follow from them: reuse before defining, typed and checkable fields, one definition with many outputs, a fallback to plain labels, and no model internals or prompts.

\pp{Three extensions.} One extension records what the model did and for what purpose. One records which model was used and how it was accessed. One marks a file as AI-generated and links it to what it was made from. In STIX each is a property extension on an existing object, and in UCO/CASE each attaches to an existing record. They follow the activity, agent and entity pattern of a standard provenance ontology~\cite{prov}. Fig.~\ref{fig:both} shows the running example in both formats.

\pp{Purpose list.} The controlled pilot vocabulary has 12 named purposes. Seven come from Marchal et al.~\cite{marchal} (such as Impersonation) and five are ours (such as CodeGeneration). Our annotators matched the list only partly (Section~\ref{sec:extract}), so it is a draft. The tool records an action that fits no named purpose as Other, with a required free-text purposeDescription. The platform experiments use the 12 named purposes without Other. Under them, an action in three of the 36 further typed records fits no value and leaves the required purpose list empty, so 33 of the 36 files pass STIX validation. Encoded with Other, all 36 typed files pass the official STIX validator, the schemas and the shape constraints. This check concerns validity only, and all other results use the encoding without Other.

\pp{Carrier object.} Core STIX~2.1 has no generic action object, so the action needs a carrier object. We tested four carriers: an Attack Flow action~\cite{attackflow}, the draft STIX event type~\cite{cor}, an attack-pattern object, and a STIX relationship from a threat actor to a tool. The default parser of the \code{stix2} Python library accepted all 12 relationship-carrier bundles but only 3 of 12 event-carrier bundles. It rejected the Attack Flow bundle we built (one example case). We chose the relationship carrier: an action is a \code{uses} relationship from the actor to the model's tool, and the action's name is the relationship's description. It holds one model per edge, and OpenCTI may merge several actions with identical actor and tool endpoints.

One definition file lists the objects, the vocabulary and the extensions. A generator writes the UCO/CASE profile with validation shapes~\cite{shacl}, the STIX extension definitions, the generated labels, and the MISP and OpenCTI files.

\begin{figure*}[t]
\centering
\begin{tikzpicture}[x=1mm,y=1mm,font=\footnotesize,
  hd/.style={font=\footnotesize\bfseries,anchor=south west,inner sep=0},
  code/.style={anchor=north west,text width=64mm,inner sep=2.4pt,align=left,font=\ttfamily\fontsize{7.4}{8.8}\selectfont,minimum height=11mm,draw=black!55,line width=0.4pt,rounded corners=1pt,fill=white},
  plain/.style={anchor=north west,text width=31mm,inner sep=2.4pt,align=left,font=\footnotesize,minimum height=11mm},
  num/.style={circle,draw=black,line width=0.5pt,font=\footnotesize\bfseries,inner sep=0pt,minimum size=4.4mm}]
\node[hd] at (6,1.5) {In plain words};
\node[hd] at (41,1.5) {UCO/CASE (Turtle)};
\node[hd] at (110.5,1.5) {STIX 2.1 (JSON)};
\node[num] at (2.4,-5.5) {1};
\node[plain] at (6,0) {\textbf{Action and purpose}\\an action that used a model; its purpose is impersonation};
\node[code] at (39,0) {ex:af1 a aix:AIAssistedActionExtension ;\\\ \ aix:aiTactic aix:Impersonation ;\\\ \ aix:automationLevel "assisted" .};
\node[code] at (110.5,0) {"ai\_tactics": [ "impersonation" ]};
\node[num] at (2.4,-20.5) {2};
\node[plain] at (6,-15) {\textbf{Model}\\the model is ExampleFaceSwap, reached as a web service};
\node[code] at (39,-15) {ex:mf1 a aix:GenerativeModelExtension ;\\\ \ aix:modelName "ExampleFaceSwap" ;\\\ \ aix:accessMode "web" .};
\node[code] at (110.5,-15) {"model\_name": "ExampleFaceSwap",\\"access\_mode": "web"};
\node[num] at (2.4,-35.5) {3};
\node[plain] at (6,-30) {\textbf{Derivation}\\the video is derived from the identity document};
\node[code] at (39,-30) {ex:sa2 a aix:SyntheticArtifactExtension ;\\\ \ aix:syntheticKind "video" ;\\\ \ aix:derivedFrom ex:passport .};
\node[code] at (110.5,-30) {"derived\_from\_refs": [\\\ \ "file--fa77f79f-0775-5ed4-..." ]};
\end{tikzpicture}
\caption{One invented running case (ExampleFaceSwap) in both formats; the same number marks the same concept. The STIX column shows only the extension properties. Code is the tool output with lines removed, never edited.}\label{fig:both}
\end{figure*}

\subsection{Filling and Checking}\label{sec:rulesdesign}
\pp{Filling the fields.} There are three ways to fill the fields. First, a case model records, for each incident, which model was used, how it was accessed, what each action did and for what purpose, and which files it produced and what each derives from. The generator writes every output from it. We wrote the 12 Original-set models, and agents that saw only the report wrote the 36 further ones. Second, a separately run encoder, an agent that had only a written convention, wrote flat, schema and standard-field encodings of the Original set. Third, an agent reading only the report outputs a structured record with an evidence quote for each fact (Section~\ref{sec:extract}). Its output was not converted to STIX or UCO/CASE.

\pp{Semantic checks.} Schemas check one field at a time. Semantic rules check a record as a whole. For example, every action names a model, every AI-generated file has a producing action, derivation has no cycle, and the kind of a file fits the purpose of the action that made it. We write ten rules in the definition file, nine active (R8, a check between automation level and purpose, is not derivable from the vocabulary). The rules are written from the meaning of the vocabulary and schemas, not from data. They are organised by the analysis classes of Mokos et al.~\cite{mokos22}, adapted from requirement statements to incident records. Incompleteness and inconsistency are covered by rules. Ambiguity and redundancy are covered only through an alias table that maps spellings of a model name to one identifier. Noise is already enforced by the schemas and shapes. Opacity, meaning facts stated without evidence, is not covered. Only violations count in the evaluation; warnings do not. One generic checker interprets the rules for STIX, and SHACL shapes are generated for UCO/CASE.

SHACL validation of CTI extracted by large language models has been studied before. ANCHOR validates schema-compliant type assignments with SHACL over UCO, STIX and a malware ontology, OntoLogX uses iterative correction when it builds ontology-grounded log graphs~\cite{anchor,ontologx}, and a related method uses SHACL constraints to enforce semantic validity over \mbox{log-derived} graphs~\cite{cotti25}. The \code{stix2-validator} already checks some cross-object requirements, for example that a reference points to the right type of object~\cite{stix2validator}. We add a small set of domain rules for \mbox{AI-involvement} records, from one definition for both formats.

\pp{Scope of the extensions.} The extensions give a typed shared representation of the selected facts, and the generator produces the STIX, UCO/CASE and platform encodings from it. We do not claim that the extensions are the only way to represent these facts, that they outperform an equivalently constrained flat encoding, or that they are interoperable across existing platforms. In this study they serve as the reference representation against which retrieval is measured.

\section{Experimental Design}\label{sec:eval}
We describe how the platforms were tested and how the incident records, annotations and questions were obtained. The study was designed and supervised by the authors. AI agents carried out the first-pass screening, annotation, the case modelling of the 36 further records, one separate encoding and extraction. The authors wrote the 12 Original-set case models. They checked that the reported tables and numerical claims match the result files and logs that were kept. They did not independently adjudicate every AI-produced annotation against the source reports. This affects the extraction and agreement studies, not the preservation results: the 12 Original-set case models behind Fig.~\ref{fig:takehome} and the exchange test were written by the authors, every retrieval count was made by a script, and only the checks on the 48-record Loaded set use agent-written case models.

\begin{table}[t]
\centering\tablesmall
\caption{Evaluation sets, fact counts and their uses.}\label{tab:sets}
\begin{tabular}{@{}>{\raggedright\arraybackslash}p{2.3cm}r>{\raggedright\arraybackslash}p{4.6cm}@{}}
\toprule
\textbf{Set} & \textbf{Size} & \textbf{Used for}\\\midrule
Screened sections & 235 & inclusion screening\\
Distinct sections & 225 & after 10 repeats\\
Included records & 128 & candidate pool (78 development, 50 held out)\\
Original set & 12 & design, faults, own routes, encoder, questions (8 offender-use, 4 controls)\\
Annotated set & 44 & agreement and extraction (36 further, 8 original; 30 development, 14 held out)\\
Loaded set & 48 & ordinary import, demonstration queries (the 44 plus 4 controls)\\\midrule
Case-model facts, Original set & 218 & route retention\\
AI-annotator facts, Original set & 124 & first-round annotators, and the AI annotators C1 and C2 for 8; compared with our models\\
AI-annotator facts, 36 further & 393 & compared with our models\\
AI-annotator facts, 44 records & 472 & C1 and C2 only; extraction scoring\\\bottomrule
\end{tabular}
\end{table}

\subsection{Platform Setup and Retrieval Measurement}\label{sec:method}
The primary measurement asks what MISP and OpenCTI keep of the AI facts. It had six parts.
\begin{enumerate}\itemsep0pt
\item \pp{Setup.} We chose MISP and OpenCTI because both are open source and differ in internal model. They ran as pinned local Docker installations, MISP 2.5.50 and OpenCTI 7.261019.0 with default import settings; the ordinary import of the Original set was repeated on OpenCTI 6.9.0 with the same pattern.
\item \pp{Records loaded.} We loaded six encodings of each Original-set record and four of each further record, the three encodings of the separately run encoder, and the labels and files that the generator writes.
\item \pp{Three routes.} The ordinary import is the platform's own STIX importer. An own route writes the facts directly through the platform's interfaces: MISP machine tags and object templates with object references, and OpenCTI custom fields defined through its programming interface after enabling a development flag. Labels carry the same facts as plain text in standard fields.
\item \pp{Retrieval.} A fact counts as kept when the platform finds it again: in MISP through a search route (name, value or tag search), in OpenCTI only through a label or custom-field filter or a stored relationship, because its full-text search also returns objects that do not contain the searched value. Derivation and links count when the relationship or object reference can be followed. Not retrievable means not found by the platform's own search and programming interface. A separate raw-storage check (101 marker values, probed in each platform's stores and exports after the ordinary STIX import; a second AI agent, re-running the check from its written specification alone, gave the same classification) found that OpenCTI did not store the extension values at all. MISP did not keep them in its data model but retained the uploaded bundle as an attachment file; retrieving that file is exploratory. Search-only counts are reported; MISP cluster reads and OpenCTI full-text search are counted separately.
\item \pp{Control extension.} One made-up property in an unrelated extension shows whether a platform keeps any extension body, not only ours.
\item \pp{TAXII.} The 12 bundles were pushed to one locally modified TAXII 2.1 server (Medallion with one local patch, 127.0.0.1 only) and pulled back with a standard client. Objects were compared one by one and the pulled bundles were validated.
\end{enumerate}
In the own routes the facts were written from our case models through the platforms' interfaces, without STIX. They show what a platform can store. They do not test its importer.

\subsection{Incidents, Annotation and Questions}\label{sec:sample}
\begin{figure}[t]
\centering
\begin{tikzpicture}[x=1mm,y=1mm,font=\footnotesize,
  st/.style={draw=black,line width=0.5pt,rounded corners=1pt,fill=white,align=center,inner sep=1.4pt,minimum height=6mm},
  side/.style={anchor=west,align=left,font=\scriptsize,inner sep=0},
  fl/.style={-{Stealth[length=1.8mm,width=1.5mm]},line width=0.6pt},
  cut/.style={densely dotted,line width=0.4pt,draw=black!60}]
\def\sx{50}
\node[st,minimum width=44mm] (b1) at (23,0) {\textbf{235} candidate report sections};
\node[st,minimum width=42mm] (b2) at (23,-10) {\textbf{225} distinct sections};
\node[st,minimum width=38mm,minimum height=8mm] (b3) at (23,-20) {\textbf{128} included\\[-0.5mm]{\scriptsize 78 development, 50 held out}};
\node[st,minimum width=30mm] (b4) at (23,-30) {\textbf{44} annotated};
\node[st,minimum width=32mm,minimum height=8mm] (b5) at (23,-40) {\textbf{48} loaded into the platforms\\[-0.5mm]{\scriptsize 44 annotated + 4 controls}};
\foreach \a/\b in {b1/b2,b2/b3,b3/b4,b4/b5} \draw[fl] (\a) -- (\b);
\draw[cut] (b1.east) -- (\sx-1,0);   \node[side] at (\sx,0) {$-$10 repeats};
\draw[cut] (b2.east) -- (\sx-1,-10); \node[side] at (\sx,-10) {$-$97 excluded: 44 AI as\\target, 33 aggregate,\\15 not the offender's\\model, 5 demos};
\draw[cut] (b4.east) -- (\sx-1,-30); \node[side] at (\sx,-30) {8 originals + 36 further,\\two AI annotators};
\end{tikzpicture}
\caption{How the sample narrowed (study window 2024 to 2025; one ATLAS case from 2020 is included). Box width is roughly proportional to the count; notes on the right give what was removed. The 36 further records were taken in SHA-256 order.}\label{fig:funnel}
\end{figure}
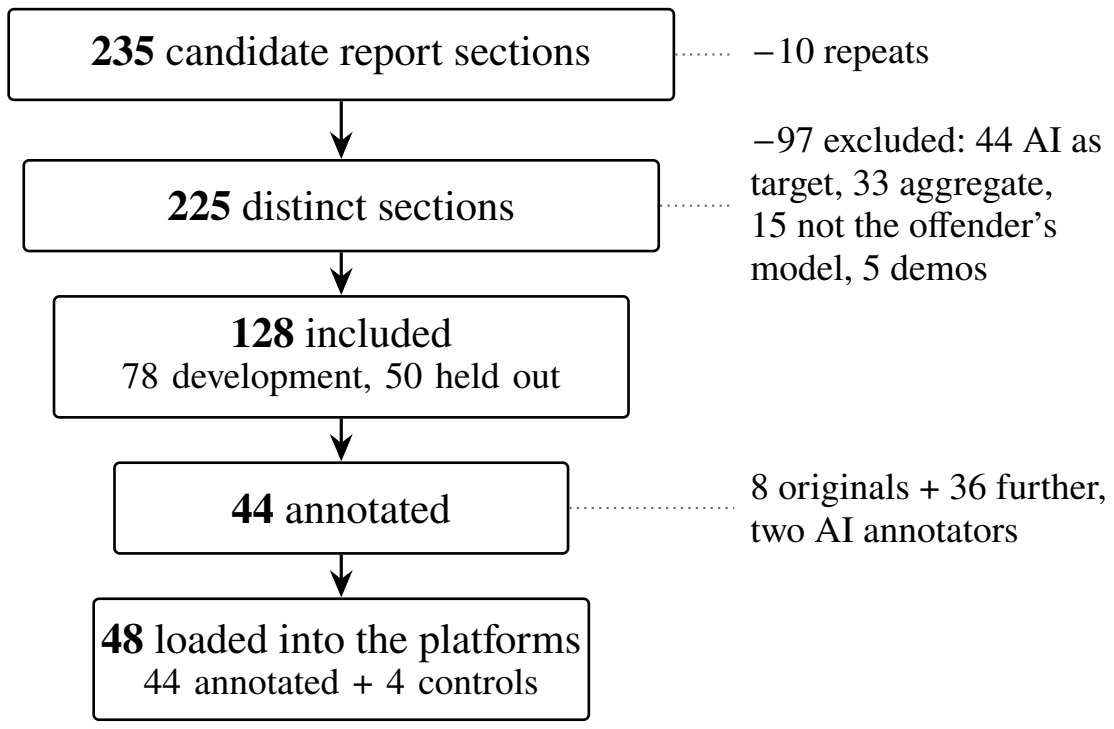

\pp{Sample.} An incident record is a report section describing a distinct named actor, campaign or case involving offender use of generative AI; the 4 controls are the exception. Several records may describe related activity, so counts are records, not verified events. The study window is 1 January 2024 to 31 December 2025. ATLAS case studies are dated by the case; one included case is a 2020 incident. Six AI screeners screened 235 candidate sections of public reports from MITRE ATLAS~\cite{atlas}, OpenAI~\cite{openai}, Anthropic~\cite{anthropic25}, Google~\cite{gtig25}, Microsoft and the AI Incident Database~\cite{aiid}. A second screener re-screened four sources, and 92 of 99 matched candidates agree (kappa 0.77). After 10 repeats of an incident already in the sample, 225 distinct sections remained. Of these, 97 did not name an offender using generative AI, and 128 were included; Fig.~\ref{fig:funnel} gives the four reasons for exclusion.

\pp{Annotators.} Two separately executed AI annotators, denoted C1 and C2, annotated the Annotated set. They were independent only as separate agent runs under one shared instruction set. They were told not to look at each other's output or our models, and they shared the purpose vocabulary. They probably share model-family biases, and exact model versions and decoding settings were not recorded. The Annotated set holds the 8 offender-use Original-set records and the first 36 included records ordered by the hash of ``annot-'' plus the candidate identifier. A hash of each identifier also set the development and held-out split, and held-out records were not used to refine the purpose list.

\pp{Fact counts.} Two first-round annotators, separate from C1 and C2, annotated the Original set, so its 8 offender-use records have four annotators and its 4 controls two. Counts of facts are clusters of equivalent facts per record and fact type. The mixed 124-fact set is used only to assess coverage of the Original-set case models. Extraction scoring drops the four controls and all facts contributed only by the first-round pair. That leaves 79 C1/C2 facts from the 8 offender-use records and 393 from the 36 further records, 472 in total. The check is 472 = (124 $-$ 15 $-$ 30) + 393. Reports are not a random sample. The sample shows that the facts can be expressed. It does not show how common such incidents are, and no record comes from a real CTI feed.

\pp{Questions and encodings.} The last of the eight competency questions (Section~\ref{sec:req}), on certainty, is only a capability check. The six encodings of each incident are plain, flat, flat in one generic extension, flat with a hand-written schema, hand-designed labels and our typed extension. They are written from our own models. A separate agent acting as an analyst, which had not seen our schema, questions or models, wrote ten further questions, hashed before any encoding was queried.

\section{Results}\label{sec:res}
The ordinary import lost the typed fields, the own routes kept most facts, an exchange from MISP into OpenCTI lost all of them, and labels kept part of them. Section~\ref{sec:import} reports these preservation results, and Sections~\ref{sec:rules} to~\ref{sec:extract} the secondary studies.

\begin{table}[t]
\centering\tablesmall
\caption{Facts found after import or delivered by exchange. Loaded set: 48 records with 305 names and 254 action links. OpenCTI own route: two write passes store all but the 38 file facts; one pass also loses the 25 action-to-file links. Exchange rows start from what the sender's own route stored.}\label{tab:routes}
\begin{tabular}{@{}>{\raggedright\arraybackslash}p{5.6cm}>{\raggedright\arraybackslash}p{2.4cm}@{}}
\toprule
\textbf{Route} & \textbf{Facts}\\\midrule
Ordinary import, MISP, names (Loaded set) & 183 of 305\\
Ordinary import, OpenCTI, action links (Loaded set) & 51 of 254\\
OpenCTI own route, two write passes & 180 of 218\\
OpenCTI own route, one write pass & 155 of 218\\
MISP to MISP, feed, with or without templates & 218 of 218\\
OpenCTI to OpenCTI, STIX, fields defined & 155 of 155\\
OpenCTI to OpenCTI, STIX, no fields (provider, access, action lost) & 92 of 155\\
MISP to OpenCTI, STIX export & 0 of 218\\
Public ATLAS and ATT\&CK relationships, MISP & none\\
Public ATLAS and ATT\&CK relationships, OpenCTI & 1073 of 1077\\
ATLAS TAXII pull, unique objects identical & 1416 of 1416\\\bottomrule
\end{tabular}
\end{table}

\subsection{Fact Preservation after Import and Exchange}\label{sec:import}
\pp{Ordinary import.} The ordinary import kept almost none of the typed data. A search through either platform found none of the 63 provider, access and purpose facts of the Original set (Fig.~\ref{fig:takehome}). On the Loaded set, MISP found only names and OpenCTI only action links (Table~\ref{tab:routes}). Labels did better in OpenCTI than in MISP, which stores provider and access mode but cannot search them. In OpenCTI, 25 of the label links were not measured: the label encoding writes them as standard \code{related-to} relationships with a label, and our scorer accepted only the types \code{consumes} and \code{produces}. Every OpenCTI label value our scorer found contains a space or hyphen and every value it missed is a single word, so the OpenCTI label counts may undercount stored labels. A control extension unrelated to AI was also not retrievable.

\pp{Importer mechanisms.} Each cell of Fig.~\ref{fig:takehome} follows from how the importer maps STIX. MISP maps no extension property into its data model and keeps the uploaded bundle only as an attached file. It keeps no relationship between the objects it turns into galaxy clusters (shared knowledge-base entries such as tools), which removes the action names and links. OpenCTI stores no extension property, not even in its exports, and merges relationships with the same type, source and target, so 21 action relationships became 9. Names are core STIX fields; OpenCTI stores them and its full-text search finds 62 of 66, but no filter reaches them, so the cell is 0 under our rule. In the exchange, MISP exports its template objects as objects of its own custom STIX type, \code{x-misp-object}, which OpenCTI drops without error. The label encoding gives each action its own attack-pattern object, so MISP finds action names there but not after the typed import.

\pp{Own routes.} The platforms' own routes kept most facts. MISP object templates with references kept all 218 facts we had encoded. MISP machine tags kept values but not derivation or links. OpenCTI custom fields kept everything except the 38 file flags, which have no slot. This needs two write passes, because one pass drops the relationship role on first create (Table~\ref{tab:routes}). Own routes need per-platform setup, and they show what a platform can store, not that the facts can be exchanged.

\pp{Exchange.} The exchange from MISP into OpenCTI lost every fact and raised no error. None of the 218 facts, stored through MISP's own route, arrived through the STIX export of MISP. MISP exports each template object as a custom object, and the OpenCTI importer marks these objects as incompatible and drops them. All 12 bundles imported without error and produced 12 empty groupings. The loss therefore occurs on the receiver's import after a successful export, and the import result does not signal it. Exchange within one platform kept the facts when the receiver had the same definitions (Table~\ref{tab:routes}). Only these routes and directions were tested. Labels, the uploaded file, the reverse direction and the OpenCTI connector for MISP were not. The loss comes from the ordinary import path and the exchange step, not from typed fields as such.

The ranking does not depend on who wrote the encodings. A separate encoder, given only a written convention and not our code, wrote three encodings of the Original set. Standard-field labels and own-route relationships again kept facts, and typed and generic extensions kept little beyond names. The encoder had only 10 of the 12 purpose values, one encoder wrote all three encodings, and only the Original set was used. Extension objects survived a TAXII round trip on the one server we tried (Table~\ref{tab:valid}).

\pp{Public data.} The public ATLAS and ATT\&CK releases carry none of our extensions. Through the ordinary import, MISP lost all their relationships and every technique link. OpenCTI kept almost all relationships and every technique link (Table~\ref{tab:routes}). The releases name a model in free text in 30 of the 37 ATLAS keyword matches and 14 of the 19 ATT\&CK matches. Of these matches, 7 ATLAS and 7 ATT\&CK items describe offender use of generative AI. All 7 ATLAS items and 3 of the 7 ATT\&CK items name a model in free text, and none of the 14 has a structured link from action to model or a derivation. These counts rest on an AI agent's hand recount, and a second agent agrees apart from one model name.

\pp{Loss in our own case models.} Our case models hold about half of the facts that the two AI annotators identified, 64 of 124 in the Original set and 202 of 393 in the 36 further records. Most missing facts are access modes, files and derivations. Against them, the route ordering is unchanged, but every number is lower.

\subsection{Validation and Rules}\label{sec:rules}
The Original-set files pass the official STIX validator, and the default parser rejects the flat custom properties and most event-carrier bundles (Table~\ref{tab:valid}). We injected six types of fault (the seen faults) into six records: a missing purpose, an invalid purpose, a dangling model link, a model link of the wrong type, a wrong extension type and a duplicate model. In STIX, our schema detected 24 of 36 applicable cases, whether generated or written by hand. Generation gave no detection advantage.

\begin{table}[t]
\centering\tablesmall
\caption{Validation checks and results.}\label{tab:valid}
\begin{tabular}{@{}>{\raggedright\arraybackslash}p{3.6cm}>{\raggedright\arraybackslash}p{2.5cm}>{\raggedright\arraybackslash}p{1.9cm}@{}}
\toprule
\textbf{Check} & \textbf{Files} & \textbf{Result}\\\midrule
Official STIX validator, generated & 11/11 & valid\\
Official STIX validator, Original set & 12/12 & valid\\
Official STIX validator, further typed & 33/36 (36/36 with Other) & valid\\
Default parser, relationship carrier & 12/12 & accepted\\
Default parser, attack-pattern & 12/12 & accepted\\
Default parser, event carrier & 3/12 & accepted\\
Default parser, flat properties & 0/12 (12/12 custom allowed) & accepted\\
Schema meta-check & 4/4 schemas & valid\\
Profile against SHACL meta-shapes & profile & conforms\\
CASE validator, typed encoding & 12/12 & no violation\\
Derivation rule against paths & test chains, 4 graphs & same closure\\
Rule-profile check (ROBOT) & profile & consistent\\
TAXII 2.1 round trip & 12/12 bundles & no loss\\\bottomrule
\end{tabular}
\end{table}

\begin{table}[t]
\centering\tablesmall
\caption{Injected faults caught by labels and by the typed encoding. \textsuperscript{a}Warning only, in 6 of 6.}\label{tab:labels}
\begin{tabular}{@{}lcc@{}}
\toprule
\textbf{Fault} & \textbf{Labels} & \textbf{Typed}\\\midrule
Purpose outside the allowed list, STIX and UCO & 0 of 6 & 6 of 6\\
Model link points to a file, STIX & 0 of 6 & 6 of 6\\
Model link points to a file, UCO & 0 of 6 & 0 of 6\textsuperscript{a}\\
All applicable injected faults, STIX & 0 of 30 & 24 of 36\\
All applicable injected faults, UCO & 6 of 30 & 24 of 36\\
Inferred derivation (synthetic four-hop chain) & no rule & yes\\\bottomrule
\end{tabular}
\end{table}

\pp{Labels.} Labels find facts but do not check them. They kept more than the typed extension for names in MISP and links in OpenCTI. In the UCO/CASE encodings they answered every query as completely as the typed one. On the platforms they kept only part of the provider, access and purpose facts (Fig.~\ref{fig:takehome}). This is the cost of the no-setup label fallback. It gives no evidence that the extension validates better than other typed schemas. A label is a free string, so a purpose outside the allowed list, a missing purpose or a file in place of a model passes silently, whereas a schema or shape reports it (Table~\ref{tab:labels}). The typed form gains nothing over a flat encoding in one generic extension with a hand-written schema, which also caught 24 of 36 faults. Both miss a dangling model link. The denominators in Table~\ref{tab:labels} differ because the wrong-extension fault does not apply to encodings without extensions.

Semantic rules added detection, but a flat encoding with the same rules did about as well (Table~\ref{tab:rules}). We froze six new fault types and the rules before the run (hashed) and injected each fault into six records. A fault counted as detected when it produced a violation absent from the unfaulted record. Schema checks alone, typed or flat, detect only the confidence fault. No condition detected an orphan model, and only 2 of 6 static likenesses marked autonomous were detected, because no automation-level rule exists. One flat fault analogue was corrected after the run because it edited a redundant field. This lowered B1 from 9 to 6 and left the other conditions unchanged. The faults and rules come from one team, so this tests coverage, not detection in the wild.

The rules produced few findings on the unfaulted case models and the extraction outputs. They produced many on the converted AI annotation records, mostly an artifact with no producing action (35 of 44 records for each annotator). An AI agent, not a human, judged a sample of 16 such hits and found 9 real gaps and 7 converter limits, so the counts overstate real incompleteness.

\begin{table}[t]
\centering\tablesmall
\caption{Unseen injected faults detected, of 33 applicable cases. T0: schema checks; T1: plus rules R1 to R5; T2: plus R1 to R10; B1: flat with a hand-written schema; B2: flat with the same rules (STIX only).}\label{tab:rules}
\begin{tabular}{@{}lccccc@{}}
\toprule
\textbf{Format} & \textbf{T0} & \textbf{T1} & \textbf{T2} & \textbf{B1} & \textbf{B2}\\\midrule
STIX & 6 & 15 & 22 & 6 & 21\\
UCO/CASE & 6 & 15 & 23 & -- & --\\\bottomrule
\end{tabular}
\end{table}

\begin{table}[t]
\centering\tablesmall
\caption{Extraction scores against the AI-produced reference.}\label{tab:extract}
\begin{tabular}{@{}>{\raggedright\arraybackslash}p{3.3cm}c>{\raggedright\arraybackslash}p{3.9cm}@{}}
\toprule
\textbf{Measure} & \textbf{Value} & \textbf{Counts}\\\midrule
Reference coverage & 0.62 & 294 of 472 reference facts\\
Extraction support rate & 0.82 & 305 of 370 extracted facts\\
Annotator matched by the other (pooled) & 0.75 & C1 and C2\\
Case models & 0.51 & 266 of 517 annotator facts\\\bottomrule
\end{tabular}
\end{table}

\pp{The UCO/CASE profile.} The profile adds checking but does not improve the answers. On the Original set, the typed, flat and tag encodings all answer six graph queries completely. Plain UCO cannot answer the provider and access questions (0 of 7 and 0 of 12). The validator rejects an action with no purpose and an automation level outside the three allowed values. The derivation rule agrees with a plain graph-query path on the one-hop chains of our case graphs. No external tool reads the profile.

\begin{figure}[t]
\centering
\input{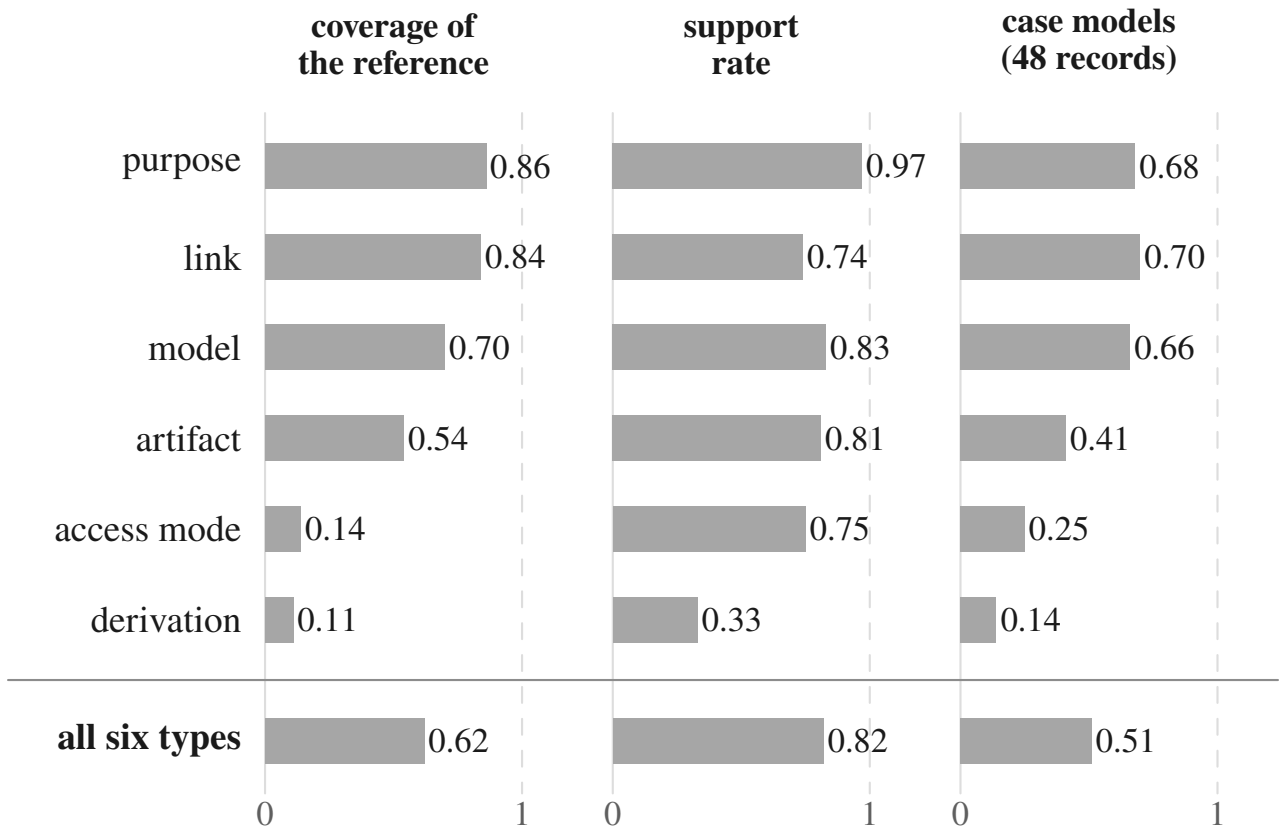}
\begin{tikzpicture}[fig,x=1mm,y=1mm]
\def\pw{17}
\newcommand{\panel}[2]{%
 \node[font=\figtag,anchor=south,align=center] at (#1+\pw/2,1.8) {#2};
 \draw[gridg] (#1,0.5) -- (#1,-44.5); \draw[gridg,dashed] (#1+\pw,0.5) -- (#1+\pw,-44.5);
 \node[note,anchor=north] at (#1,-45) {0}; \node[note,anchor=north] at (#1+\pw,-45) {1};
}
\newcommand{\xbar}[3]{%
 \fill[black!35] (#1,#2-1.5) rectangle (#1+\pw*#3,#2+1.5);
 \node[font=\figsmall,anchor=west,inner sep=0.6pt] at (#1+\pw*#3,#2) {#3};
}
\panel{19}{coverage of\\the reference}
\panel{42}{support\\rate}
\panel{65}{case models\\(48 records)}
\foreach \y/\lab/\a/\b/\c in {-3/purpose/0.86/0.97/0.68, -9/link/0.84/0.74/0.70, -15/model/0.70/0.83/0.66, -21/artifact/0.54/0.81/0.41, -27/access mode/0.14/0.75/0.25, -33/derivation/0.11/0.33/0.14}{
 \node[anchor=east,inner sep=0,font=\figtext] at (17.5,\y) {\lab};
 \xbar{19}{\y}{\a}\xbar{42}{\y}{\b}\xbar{65}{\y}{\c}
}
\draw[ruleg,line width=0.4pt] (2,-37) -- (86,-37);
\node[anchor=east,inner sep=0,font=\figtext\bfseries] at (17.5,-41) {all six types};
\xbar{19}{-41}{0.62}\xbar{42}{-41}{0.82}\xbar{65}{-41}{0.51}
\end{tikzpicture}
\caption{Agreement of the extraction agent with the AI-produced reference, per fact type. Coverage and support rate are measured on 44 records. Coverage: share of reference facts that the agent found. Support rate: share of the agent's facts that the reference supports. Case models: share of annotator facts held in our case models. The two annotators match each other on 0.75 of facts.}\label{fig:extract}
\end{figure}

\subsection{Extraction and Queries}\label{sec:extract}
\pp{Extraction.} Given only a report, an AI agent reproduced 62\% of the reference facts (Table~\ref{tab:extract}). Agents read only the public report, once per Annotated-set record. They were scored against the facts the two AI annotators identified. The scores therefore measure agreement with AI-produced annotations, not accuracy against human-adjudicated ground truth. The reference is the union of the facts stated by C1 or C2, after clustering with the shared matcher. Matching is directional, and several extracted facts can match one reference cluster, so the matched counts differ. These are agreement measures, not precision and recall from one confusion matrix. The case-model row uses a different fact set, the annotator facts of the Loaded set (Fig.~\ref{fig:extract}). All 44 outputs were valid against the schema, and every evidence quote was found verbatim in the source. This checks traceability, not whether a quote entails its field or whether the extraction is complete. Purposes, links and models were filled best. Derivations (0.11) and access modes (0.14) were mostly left unstated.

C1 and C2 agree moderately on whether a fact is stated (kappa 0.55 to 0.66). The pooled kappa on the purpose labels is inflated by the many absent labels. Stricter readings give Krippendorff's alpha of 0.74 overall and 0.65 on held-out records, and kappa 0.42 between the two first-round annotators on the Original set, below 0.7. Two values (AppropriatedLikeness, Counterfeit) reach lower agreement, and a revision on development records did not improve held-out agreement.

\pp{Demonstration queries.} Both platforms answered four demonstration queries completely from the records written through their own routes (Table~\ref{tab:queries}). The queries ask which incidents involve impersonation (Q1), which models are shared between incidents (Q2), which files derive from which (Q3) and which incidents involve content drafting (Q4). The shortfall against annotator facts lies in what our records hold, and 16 of the 25 returned edges were not adjudicated. Q2 undercounts reuse because one model has three names. No analyst study was done.

Every encoding that carries the facts answers our own eight questions equally, apart from one incident where the typed STIX encoding answers one pair only in part. This is a fidelity check and gives no evidence about the extensions. Four of the ten separately written questions ask for facts outside AI involvement, so no encoding answers them. On the other six, all such encodings answer alike, apart from one traceability fact in the relationship carrier. The case model, not the encoding, limits the answers.

\section{Related Work}\label{sec:rw}
Table~\ref{tab:rw} compares what the closest options record: native STIX~2.1, the ATLAS STIX release~\cite{atlas}, the MISP object \code{ai-chat-prompt}~\cite{mispchat}, the Agent Threat Rules (ATR) extension~\cite{atr} and ours. The judgements are against our own schema and come from sources read first-hand or from our measurements. A row requires an explicit AI marker, so generic file objects and derived-from relationships are not counted. The ATR extension was read from its repository description. Only our extensions were measured through the ordinary import of MISP and OpenCTI (Section~\ref{sec:res}), and they do not record prompts.

Section~\ref{sec:rulesdesign} describes prior work on validating extracted graphs.

AI components now take part in security operations themselves, from triage and remediation in security information and event management (SIEM)~\cite{koutidis2026crasiem,koutidis2026nemo} to compliance self-assessment, where AI-suggested correlations can spread errors~\cite{kekatos2026amplifier}. Runtime monitors check the actions of tool-using language-model agents~\cite{kekatos2026agentrv} and security properties over edge-IoT event streams~\cite{kekatos2026edgeiot,kekatos2026fabric}, and explainable rule mining turns packet captures into readable patterns~\cite{sinha2026csr}. The intelligence that such systems produce is shared through the same platforms and faces the same import and exchange paths.

\begin{table}[t]
\centering\tablesmall
\caption{Demonstration queries on both platforms.}\label{tab:queries}
\begin{tabular}{@{}>{\raggedright\arraybackslash}p{1.65cm}>{\raggedright\arraybackslash}p{1.35cm}>{\centering\arraybackslash}p{1.3cm}>{\centering\arraybackslash}p{1.45cm}>{\raggedright\arraybackslash}p{1.85cm}@{}}
\toprule
\textbf{Query} & \textbf{Returned} & \textbf{Annotator facts} & \textbf{Found among annotator facts} & \textbf{Decision it informs}\\\midrule
Q1 impersonation & 9 incidents & 11 & 9 & where identity checks matter\\
Q2 same model & 8 models & 9 groups & 4 & correlates incidents by model\\
Q3 derivations & 25 edges & 64 & 9 & reconstructs a synthetic-media chain\\
Q4 content drafting & 21 incidents & 26 & 21 & AI-assisted social engineering versus technical artifacts\\\bottomrule
\end{tabular}
\end{table}

\begin{table}[t]
\centering\tablesmall
\caption{What existing options record, judged against our own schema, so the Ours column is Yes by construction. F: read first-hand; part.: partial; \textit{n.m.}: not measured.}\label{tab:rw}
\begin{tabular}{@{}>{\raggedright\arraybackslash}p{2.9cm}ccccc@{}}
\toprule
\textbf{Recorded fact} & \textbf{STIX 2.1} & \textbf{ATLAS} & \textbf{MISP chat} & \textbf{ATR} & \textbf{Ours}\\
 & (F) & (F) & (F) & (F) & \\\midrule
Model identity & part. & No & Yes & No & Yes\\
How accessed & No & No & No & No & Yes\\
Purpose of use & part. & part. & part. & No & Yes\\
Explicitly identifies AI-generated artifacts & No & No & No & No & Yes\\
Typed AI-artifact derivation & No & No & No & No & Yes\\
AI fields schema-checked & No & No & n.m. & n.m. & Yes\\\bottomrule
\end{tabular}
\end{table}

DISINFOX is a platform for disinformation incidents with a custom model based on STIX~2, techniques from the DISARM framework and an OpenCTI connector, tested on more than 100 incidents~\cite{disinfoxplat,disinfox}. We found no AI-generation fields in its published description, whereas we model generative-AI action and artifact provenance and measure its preservation across routes. A survey of AI for CTI generation and sharing divides the stage into extraction, normalisation and enrichment, codification and distribution~\cite{sokcti}. It reports that language-model outputs recover only part of the evidence. Our primary evaluation concerns the codification and distribution stages; the extraction study is exploratory. The AI Incident Database~\cite{aiid}, the AI incidents monitor of the Organisation for Economic Co-operation and Development~\cite{oecdaim} and the MIT AI Risk Repository~\cite{mitrisk} record harms or risks, not an offender's use. MITRE's AI Incident Sharing project uses a STIX bundle but covers attacks against \mbox{AI-enabled} systems. We read its blog and form, not its schema~\cite{ctid}. An issue in the misp-stix converter reports an import failure on an extension definition, fixed in 2026~\cite{mispstix,mispissue}.

\pp{Scope of the novelty claims.} To our knowledge, among the sources searched, no earlier work does the following. (i) It defines STIX~2.1 extensions or a UCO/CASE profile for an offender's use of generative AI with model, access mode, purpose, generated files and derivation as typed fields. The closest is the MISP object \code{ai-chat-prompt}~\cite{mispchat}, in MISP format only; the ATR extension and MITRE's sharing project concern attacks on AI. (ii) It generates STIX definitions, a UCO/CASE profile and MISP and OpenCTI artifacts from one definition; the LinkML framework emits schemas, ontologies and shape constraints from one schema~\cite{linkml}. (iii) It reports numbers on how MISP, OpenCTI and a TAXII server treat extension definitions. (iv) It provides a scoped correspondence between the proposed fields when attached to existing STIX and UCO/CASE objects; it is not a general STIX-to-UCO converter, for which only partial mappings and one early converter exist~\cite{stixtouco}. (v) It scores extraction of these fields against two annotators.

\section{Discussion}\label{sec:lim}
We state what the results support, which methodological choices bound them, and what was not tested.

\pp{Supported conclusions.} The preservation measurements are the main evidence of this paper, and the extensions serve as the reference representation that they test. The typed representation did not detect more faults than a flat one. A flat encoding with the same hand-written rules detected 21 of 33, against 22 (STIX) and 23 (UCO/CASE) for the typed conditions. What the design adds is that one definition produces the rules for both formats. The value of the extensions as a shared semantic contract and their reusability are design properties that we did not measure.

\pp{Recommendations.} The importers behaved as the standard allows, but none reported what it dropped. Importers should report, per object, the extension properties they did not map. MISP already keeps the uploaded bundle and OpenCTI already marks custom objects as incompatible, so the information exists at import time. Producers and sharing communities should test exchange at the level of retrievable facts, for example with marker values and a control extension as used here. A cross-platform route would detect the properties a receiver does not declare, carry them into slots the receiver keeps (OpenCTI custom fields, MISP object templates) and map each extension definition to those slots. Because our generator writes both from one definition, the mapping could be generated. We have not built or measured such a route.

\pp{Methodological disclosures.} The reference annotations are AI-produced and not human-adjudicated, and agent execution metadata was not retained; this affects only case-model coverage, the extraction study and the agreement analysis. The injected faults and the rules were written by the same team, and an AI agent judged the real rule findings. Our case models hold about half of the facts identified by the two AI annotators, and the route measurements count facts in our case models and injected faults. The fact-level counts rest on 12 records, and each cell of Fig.~\ref{fig:takehome} is one load, not a repeated trial; the raw-storage check reproduced the typed-import cells on fresh installations, and the direction of the ordinary-import result held on all 48 loaded records, on a second OpenCTI version and for a control extension unrelated to AI. The platform results cover one version of each platform for the main runs, the tested import paths and our own records, and the own-route exchange used a MISP feed and not MISP synchronisation. The TAXII round trip used one locally modified server. The real-data operator scripts were not hashed before the run, and a checker re-ran with hashed scripts; one ATT\&CK item is missing from the sample, and the offender-use denominators are a hand recount by an AI agent. The sample comes from vendor and database reports, and ATLAS and the database were screened once. The primary ProKYC report was not fetched. The \code{aix:} labels are a private convention that no platform interprets, and we did not examine their security.

\pp{Not tested.} We did not test a second TAXII server, production and platform-own TAXII services, live CTI feeds, other platforms or further versions, the file-upload import route, per-fact-type retention through the own routes on the 36 further records, or any benefit to analysts. The extracted records were not converted to STIX or UCO/CASE, and UCO/CASE output was not exported. We do not propose a new ontology~\cite{ocai,scope} or a full STIX-to-UCO mapping, and the extraction results do not establish reliable extraction from new reports or how common such incidents are.

\pp{Ethics.} We record only facts in public reports, no offender prompts or model internals, and did not assess dual-use risk.

\pp{Reproducibility.} The artifact is available from the corresponding author on request. The tool version is 0.4.0. The archive contains a Dockerfile and a table from each claim to its file and command. The per-fact-type counts and the remaining case material are available with the artifact. With Docker, one build and one run reproduce the offline claims, and \code{aix reproduce} compares the stored outputs of the others with the paper. The platform imports need MISP and OpenCTI installations that the archive does not include. Our tool, code, schemas, generated files, case files and annotations are licensed under the Apache License 2.0, and third-party material keeps its own licence. The reproduction workflow has not been executed outside the author team.

\section{Conclusion}
In this paper, we studied whether facts about offenders' use of generative AI can still be found after they are imported into, or exchanged between, MISP and OpenCTI. A valid STIX record did not guarantee a retrievable fact. Through the ordinary STIX import, the typed extension fields could not be found on either platform, and a control extension unrelated to AI was lost in the same way. An export from MISP into OpenCTI delivered none of the 218 facts, and both steps reported success, so the loss was silent. Each platform's own route kept almost all the facts we had encoded, but it needs setup on each platform and does not carry facts between platforms. Labels need no setup and keep part of the facts, with less structure and no checking. The typed extensions let one definition produce the STIX, UCO/CASE, MISP and OpenCTI files and the semantic checks, and they detected faults about as well as a flat encoding with the same rules. These results rest on 12 records for the fact counts, one version of each platform, and AI-produced references for the extraction study. Importers should report the extension properties they drop, and sharing communities should test exchange routes by what the receiver can retrieve. Future work will test further platforms, versions and exchange routes such as MISP synchronisation and OpenCTI connectors, and will add a human-adjudicated sample.

\section*{Acknowledgment}
This work has received funding from the European Union's Digital Europe Programme under grant agreement No~101249702 (CYBER-BRIDGE). The authors used Anthropic's Claude to assist with the editing of the manuscript and the automation of the experiments.

\bibliographystyle{IEEEtran}
\bibliography{refs}

\begin{thebibliography}{10}
\providecommand{\url}[1]{#1}
\csname url@samestyle\endcsname
\providecommand{\newblock}{\relax}
\providecommand{\bibinfo}[2]{#2}
\providecommand{\BIBentrySTDinterwordspacing}{\spaceskip=0pt\relax}
\providecommand{\BIBentryALTinterwordstretchfactor}{4}
\providecommand{\BIBentryALTinterwordspacing}{\spaceskip=\fontdimen2\font plus
\BIBentryALTinterwordstretchfactor\fontdimen3\font minus
  \fontdimen4\font\relax}
\providecommand{\BIBforeignlanguage}[2]{{%
\expandafter\ifx\csname l@#1\endcsname\relax
\typeout{** WARNING: IEEEtran.bst: No hyphenation pattern has been}%
\typeout{** loaded for the language `#1'. Using the pattern for}%
\typeout{** the default language instead.}%
\else
\language=\csname l@#1\endcsname
\fi
#2}}
\providecommand{\BIBdecl}{\relax}
\BIBdecl

\bibitem{stix21}
{OASIS Cyber Threat Intelligence TC}, ``{STIX} version 2.1,'' OASIS Standard,
  10 June 2021, docs.oasis-open.org/cti/stix/v2.1/os/stix-v2.1-os.html, 2021.

\bibitem{mispstix}
C.~Studer and {CIRCL}, ``misp-stix: conversion between {MISP} and {STIX}
  formats, release notes 2026.3.13 to 2026.10.12,''
  https://github.com/MISP/misp-stix, 2026.

\bibitem{opencti}
{OpenCTI Platform}, ``{OpenCTI} connectors and platform,''
  github.com/OpenCTI-Platform, Apache-2.0, 2026.

\bibitem{stixedp}
R.~Piazza, ``{STIX} extension definition policy version 1.0,'' OASIS Committee
  Note Draft 01, 31 March 2025,
  https://docs.oasis-open.org/cti/stix-edp/v1.0/stix-edp-v1.0.html, 2025.

\bibitem{kekatos2026cti}
N.~Kekatos, M.~Curc\u{a}, G.~Koutidis, M.~Nena, T.~Nianios, R.-{\c{S}}.
  {\c{S}}andru, M.~Ioannou, and C.~Bratsas, ``From sandbox to enforcement:
  Confidence-qualified threat intelligence for critical infrastructure,'' Int.
  Conf. on Critical Information Infrastructures Security (CRITIS),
  arXiv:2610.07310, 2026.

\bibitem{kekatos2026cyberbridge}
N.~Kekatos, G.~Koutidis, C.~Bratsas, S.~Bucur, A.-M. Chirlejan, M.~Curca,
  A.~Fountoulakis, M.~Ioannou, P.~Lacatus, A.~Lekidis, E.~Charalambous,
  A.~Michael, T.~Nianios, S.~Purcaru, and A.~Voulgaridis, ``The {Cyber-Bridge}
  project: An {AI}-powered platform for cross-border cybersecurity, compliance
  and forensics in the {EU},'' in \emph{Proc. IEEE Int. Conf. on Cyber Security
  and Resilience (CSR)}, 2026, pp. 565--570.

\bibitem{kekatos2026cyberfort}
N.~Kekatos, G.~Koutidis, M.~Curca, A.~Fountoulakis, M.~Ioannou, M.~Ioannou,
  E.~Iosif, P.~Lacatus, A.~Lekidis, A.~Michael, and T.~Nianios, ``{CYBERFORT}:
  A compliance-chain platform operationalising the {Cyber Resilience Act} for
  {SMEs},'' in \emph{Proc. IEEE Int. Conf. on Cyber Security and Resilience
  (CSR)}, 2026, pp. 655--660.

\bibitem{openai}
{OpenAI}, ``Disrupting malicious uses of {AI}: reports of february 2024, june
  2025 and october 2025,''
  \url{https://openai.com/index/disrupting-malicious-uses-of-ai-by-state-affiliated-threat-actors/},
  \url{https://openai.com/global-affairs/disrupting-malicious-uses-of-ai-june-2025},
  \url{https://openai.com/global-affairs/disrupting-malicious-uses-of-ai-october-2025},
  2025.

\bibitem{anthropic25}
{Anthropic}, ``Detecting and countering misuse of {AI}: August 2025,''
  anthropic.com/news/detecting-countering-misuse-aug-2025, 2025.

\bibitem{gtig25}
{Google Threat Intelligence Group}, ``Adversarial misuse of generative {AI},''
  https://cloud.google.com/blog/topics/threat-intelligence/adversarial-misuse-generative-ai,
  Jan. 2025.

\bibitem{marchal}
N.~Marchal, R.~Xu, R.~Elasmar, I.~Gabriel, B.~Goldberg, and W.~Isaac,
  ``Generative {AI} misuse: A taxonomy of tactics and insights from real-world
  data,'' arXiv:2406.13843 (191 cases, 1 Jan 2023 to 5 Mar 2024, after
  de-duplication), 2024.

\bibitem{sokcti}
S.~Vasan, H.~Benkraouda, J.~Chen \emph{et~al.}, ``A {SoK} for {SoCs}: Reading
  the {TI} leaves on {AI} for cyber threat intelligence generation and
  sharing,'' arXiv:2609.01174, 2026.

\bibitem{atlas}
{MITRE}, ``{ATLAS}: Adversarial threat landscape for {AI} systems, case studies
  (data release, apache-2.0),'' atlas.mitre.org, 2026.

\bibitem{cointel}
M.~Young, ``{AI} deepfake tool on ``new level'' at bypassing crypto exchange
  {KYC}: Report,'' Cointelegraph, 11 October 2024,
  https://cointelegraph.com/news/ai-deepfake-tool-crypto-exchange-kyc-cato-networks,
  2024.

\bibitem{case17}
E.~Casey, S.~Barnum, R.~Griffith, J.~Snyder, H.~van Beek, and A.~J. Nelson,
  ``Advancing coordinated cyber-investigations and tool interoperability using
  a community developed specification language,'' \emph{Digital Investigation},
  vol.~22, pp. 14--45, 2017.

\bibitem{caseorg}
{Cyber Domain Ontology Project}, ``{CASE}: Cyber-investigation analysis
  standard expression, release 1.5.0,'' https://caseontology.org/, 2026.

\bibitem{mispissue}
{MISP-STIX contributors}, ``Issue 81: converting {STIX} 2.1 indicator data with
  extension-definition objects raises {UnknownStixObjectTypeError} (closed 29
  apr 2026),'' https://github.com/MISP/misp-stix/issues/81, 2026.

\bibitem{shacl}
H.~Knublauch and D.~Kontokostas, ``Shapes constraint language ({SHACL}),'' W3C
  Recommendation, 20 July 2017, 2017.

\bibitem{prov}
T.~Lebo, S.~Sahoo, and D.~McGuinness, ``{PROV-O}: The {PROV} ontology,'' W3C
  Recommendation, 30 April 2013, 2013.

\bibitem{aiid}
{Responsible AI Collaborative}, ``{AI} incident database,''
  incidentdatabase.ai, 2026.

\bibitem{attackflow}
{MITRE Center for Threat-Informed Defense}, ``Attack flow: a language for
  describing how adversaries sequence techniques,''
  github.com/center-for-threat-informed-defense/attack-flow, release v4.1.0 of
  14 October 2026, Apache-2.0, 2026.

\bibitem{cor}
{OASIS Cyber Threat Intelligence TC}, ``Common objects repository: Incident
  extension suite,'' github.com/oasis-open/cti-stix-common-objects, draft of 7
  March 2025, 2025.

\bibitem{mokos22}
K.~Mokos, T.~Nestoridis, P.~Katsaros, and N.~Bassiliades, ``Semantic modeling
  and analysis of natural language system requirements,'' \emph{IEEE Access},
  vol.~10, pp. 84\,094--84\,119, 2022.

\bibitem{anchor}
S.~Kim, J.~Kim, D.~Kang, D.~Kim, and I.~Lee, ``Schema-agnostic knowledge graph
  construction via hybrid ontology discovery for cyber threat intelligence,''
  arXiv:2606.01208, 2026.

\bibitem{ontologx}
L.~Cotti, I.~Drago, A.~Rula, D.~Bianchini, and F.~Cerutti, ``{OntoLogX}:
  Ontology-guided knowledge graph extraction from cybersecurity logs with large
  language models,'' \emph{Advanced Intelligent Systems}, vol.~8, no.~6, p.
  e202501381, 2026.

\bibitem{cotti25}
L.~Cotti, A.~Rula, D.~Bianchini, and F.~Cerutti, ``Enabling transparent cyber
  threat intelligence combining large language models and domain ontologies,''
  in \emph{Joint Proc. 1st Workshops XAI-KRKG and UCEX-XAI}, ser. CEUR Workshop
  Proceedings, vol. 4172, 2025, pp. 95--108, arXiv:2509.00081.

\bibitem{stix2validator}
{OASIS Cyber Threat Intelligence TC}, ``{stix2-validator} documentation:
  mandatory and optional checks for {STIX}~2.1,''
  https://stix2-validator.readthedocs.io/en/latest/, version 3.2.0, read 20 Oct
  2026, 2026.

\bibitem{mispchat}
{MISP Project}, ``{MISP} object template ai-chat-prompt, version 2
  (misp-objects),'' https://github.com/MISP/misp-objects,
  objects/ai-chat-prompt/definition.json, read 20 Oct 2026, 2026.

\bibitem{atr}
{Agent Threat Rules project}, ``Agent threat rules: an open detection-rule
  format for {AI} agent threats, with a {STIX} 2.1 extension specification,''
  https://github.com/Agent-Threat-Rule/agent-threat-rules, 2026.

\bibitem{koutidis2026crasiem}
G.~Koutidis, N.~Kekatos, M.~{Korgiala-Karyda}, A.~Lekidis, and T.~Nianios,
  ``Preparing an {AI}-augmented {SIEM} for the {EU} {Cyber Resilience Act}: A
  practitioner case study,'' in \emph{Proc. IEEE Int. Conf. on Cyber Security
  and Resilience (CSR)}, 2026, pp. 738--743.

\bibitem{koutidis2026nemo}
G.~Koutidis, N.~Kekatos, T.~Nianios, and A.~Lekidis, ``Constrained-action {AI}
  remediation for {SIEM/XDR} via a {NeMo-Guardrails} proxy,'' in \emph{Proc.
  IEEE Int. Conf. on Cyber Security and Resilience (CSR)}, 2026, pp. 871--876.

\bibitem{kekatos2026amplifier}
N.~Kekatos, M.~Ioannou, M.~{Korgiala-Karyda}, A.~Lekidis, and T.~Nianios, ``The
  amplifier effect: Human-factor risks of {AI}-suggested correlation and
  auto-propagation in multi-framework {GRC} self-assessment,'' in \emph{Proc.
  IEEE Int. Conf. on Cyber Security and Resilience (CSR)}, 2026, pp. 859--864.

\bibitem{kekatos2026agentrv}
N.~Kekatos, S.~Basagiannis, M.~Chintri, A.~Lekidis, T.~Nianios, I.~Seitoglou,
  A.~Temperekidis, and P.~Katsaros, ``Formal runtime verification for
  tool-using {LLM} agents: An offline same-benchmark study on {AgentDojo} and
  {STAC},'' in \emph{Proc. 8th Joint Workshop on CPS \& IoT Security and
  Privacy (CPSIoTSec)}.\hskip 1em plus 0.5em minus 0.4em\relax ACM, 2026, pp.
  129--142.

\bibitem{kekatos2026edgeiot}
N.~Kekatos, M.~Chintri, P.~Katsaros, A.~Lekidis, T.~Nianios, I.~Seitoglou, and
  S.~Basagiannis, ``Hierarchical security monitoring for edge-{IoT}: A formal
  methods approach,'' in \emph{Proc. IEEE Int. Conf. on Cyber Security and
  Resilience (CSR)}, 2026, pp. 571--576.

\bibitem{kekatos2026fabric}
N.~Kekatos, M.~Chintri, P.~Katsaros, A.~Lekidis, T.~Nianios, I.~Seitoglou,
  A.~Temperekidis, and S.~Basagiannis, ``A resilient runtime-verification
  fabric for security monitoring of critical edge-{IoT} infrastructure,'' Int.
  Conf. on Critical Information Infrastructures Security (CRITIS),
  arXiv:2610.07282, 2026.

\bibitem{sinha2026csr}
P.~Sinha, N.~Kekatos, S.~Basagiannis, A.~A. {Bruto da Costa}, A.~Lekidis,
  P.~Mitra, T.~Nianios, and E.~Papageorgiou, ``Explainable rule mining of
  {IPv6} extension-header presence patterns from paired-vantage captures,'' in
  \emph{Proc. IEEE Int. Conf. on Cyber Security and Resilience (CSR)}, 2026,
  pp. 789--794.

\bibitem{disinfoxplat}
F.~S. Gonz{\'a}lez, J.~Pastor-Galindo, and J.~A. Ruip{\'e}rez-Valiente,
  ``{DISINFOX}: an open-source threat exchange platform serving intelligence on
  disinformation and influence operations,'' arXiv:2504.01803, 2025.

\bibitem{disinfox}
------, ``Toward interoperable representation and sharing of disinformation
  incidents in cyber threat intelligence,'' arXiv:2502.20997, 2025.

\bibitem{oecdaim}
{OECD}, ``{OECD} {AI} incidents and hazards monitor (beta),''
  oecd.ai/en/incidents, 2026.

\bibitem{mitrisk}
{MIT AI Risk Initiative}, ``The {AI} risk repository,''
  https://airisk.mit.edu/, 2026.

\bibitem{ctid}
{MITRE Center for Threat-Informed Defense}, ``Threat-informed defense to secure
  {AI} (ai incident sharing project; blog post of 30 september 2024),''
  ctid.mitre.org/blog/2024/09/30/threat-informed-defense-to-secure-ai/, 2024.

\bibitem{linkml}
S.~A.~T. Moxon, H.~Solbrig, N.~L. Harris \emph{et~al.}, ``{LinkML}: an open
  data modeling framework,'' \emph{GigaScience}, vol.~15, p. giaf152, 2025.

\bibitem{stixtouco}
Batsiris, ``{StixToUco}: mapping of {STIX} data to the {UCO} ontology and
  conversion to {RDF},'' https://github.com/Batsiris/StixToUco, last push 11
  Oct 2025, no licence stated, 2025.

\bibitem{ocai}
D.~K. Gill and E.~Karafili, ``A novel ontology for cyber-attack attribution and
  investigation,'' \emph{Forensic Science International: Digital
  Investigation}, vol.~57, p. 302102, 2026.

\bibitem{scope}
Y.~C. Tok, D.~Y. Zheng, and S.~Chattopadhyay, ``A smart city infrastructure
  ontology for threats, cybercrime, and digital forensic investigation,''
  \emph{Forensic Science International: Digital Investigation}, vol.~52, 2025,
  arXiv:2408.02023.

\end{thebibliography}
\end{document}